# Shooting and Scattering Approach for Millimeter-Wave Body-Scan Modeling

Wenyi Shao

***Abstract*— A shooting and scattering method (SSM) is proposed for efficiently modeling of millimeter-wave whole-body scanning. Unlike conventional techniques such as the shooting and bouncing ray (SAR) method, the proposed SSM does not trace launched rays all the way to the receiver. Instead, it assumes that a valid propagation path must exist as long as a scattering point lies in the line-of-sight and covered by the beam of both the transmitter and the receiver. This assumption eliminates the need to solve Fresnel equations on complex surfaces, significantly improving computational efficiency. In addition, in recent years, many threat items have been deliberately fabricated using dielectric materials to evade detection. This work addresses wave penetration through low-permittivity materials, which were previously either entirely ignored or, when considered, modeled only through surface reflection without accounting for internal penetration. To address this limitation, a modeling approximation is introduced to simulate wave transmission through such materials in a computationally efficient manner. The simulation data generated by the proposed SSM is used for whole-body image reconstruction via fast Fourier transform (FFT). Results demonstrate that the synthesized data achieves acceptable accuracy and can be effectively applied to model potential threats composed of low-permittivity materials.**

## I. Introduction

MILLIMETER-wave (MMW) body scanners are widely deployed for security screening at airport checkpoints and restricted-access areas. Compared to traditional metal detectors, which simply trigger an alert when metallic objects are nearby, MMW scanners provide high-resolution, whole-body images that enable detailed inspection. In addition, MMW radiation is non-ionizing, making it safer for passengers compared to conventional X-ray-based systems.

There are two main types of body scanners commonly deployed at airports today. Both utilize a multi-input-multi-output (MIMO) antenna array– typically consisting of hundreds or even thousands of antenna elements—to form a synthetic aperture. The first type employs two-dimensional (2D) antenna panels [1-12], typically positioned in front of and behind the passenger. The other type adopts a cylindrical configuration [13-20], with antennas arranged around the passenger to enable full or partial 360-degree coverage. Alternatively, a mechanically movable linear array can be used to synthesize a 2D or circular aperture, offering a cost-effective solution for scan implementation.

Simulations of mm-wave body scanning are valuable for evaluating scanner efficacy, assessing image reconstruction algorithms, and informing the design of next-generation whole-body scanners. Although the distance between the body and the array is relatively small, it remains on the order of tens to hundreds of mm-wave wavelengths. As a result, full-wave simulation methods [21-27], commonly used for near-field modeling, are computationally prohibitive for this application. In contrast, ray tracing methods such as the shooting-and-bouncing-ray (SBR) technique, widely employed in wireless communication to estimate signal propagation paths, offer a more computationally efficient alternative for this scenario [28, 29]. However, standard SBR primarily models specular reflections (with some variants incorporating diffraction [30]), typically neglecting scattering effects, but which are of particular interest in mm-wave security imaging. To address this limitation, the HFSS SBR+ method was developed to incorporate scattering by introducing surface roughness into the phantom model [30, 31]. In this approach, flat surfaces are approximated by aggregations of small spheres with varying radii – on the scale of a few hundred micrometers ($10^{-4}$ m) – to better represent realistic physical interactions. Scattering is then modeled as a form of reflection on these spherical surfaces [31]. However, this method is computationally intensive due to this significant overhead and calculating the local reflectance on curved surfaces.

Lately, a path generation method based on pre-defined scattering points (PDSP) has been developed to model the body screening problem [18, 19]. In this method, scattering points are first distributed approximately uniformly across the surface of the human body model, with the spacing determined by the desired resolution. Propagation paths are then constructed between these points and the transmitter and receiver antennas, under the assumption that a valid path must exist whenever the point lies within the line-of-sight of both antennas. These pre-defined points serve as scattering centers and represent the interaction between the incident waves and the body. Because the scattering points are established prior to simulation, there is no need to explicitly model surface roughness or compute ray-surface interactions via local geometry and Fresnel equations. This significantly reduces computational complexity. However, while the scattering points are uniformly distributed on the model surface, the rays launched from the antennas are unevenly spaced in angular or spatial distribution, leading to an artificially irregular radiation power density. This irregularity is not a physical consequence of the antenna’s gain pattern (which naturally leads to non-uniform energy distribution), but rather a byproduct of the discretization method used in the simulation. In addition to this mismatch, even though the scattering point spacing was set as fine as a quarter-wavelength at the highest operating frequency, the reconstructed images still exhibit noticeable discontinuities – appearing as isolated dots – due to the lack of modeled scattering interactions between neighboring points.

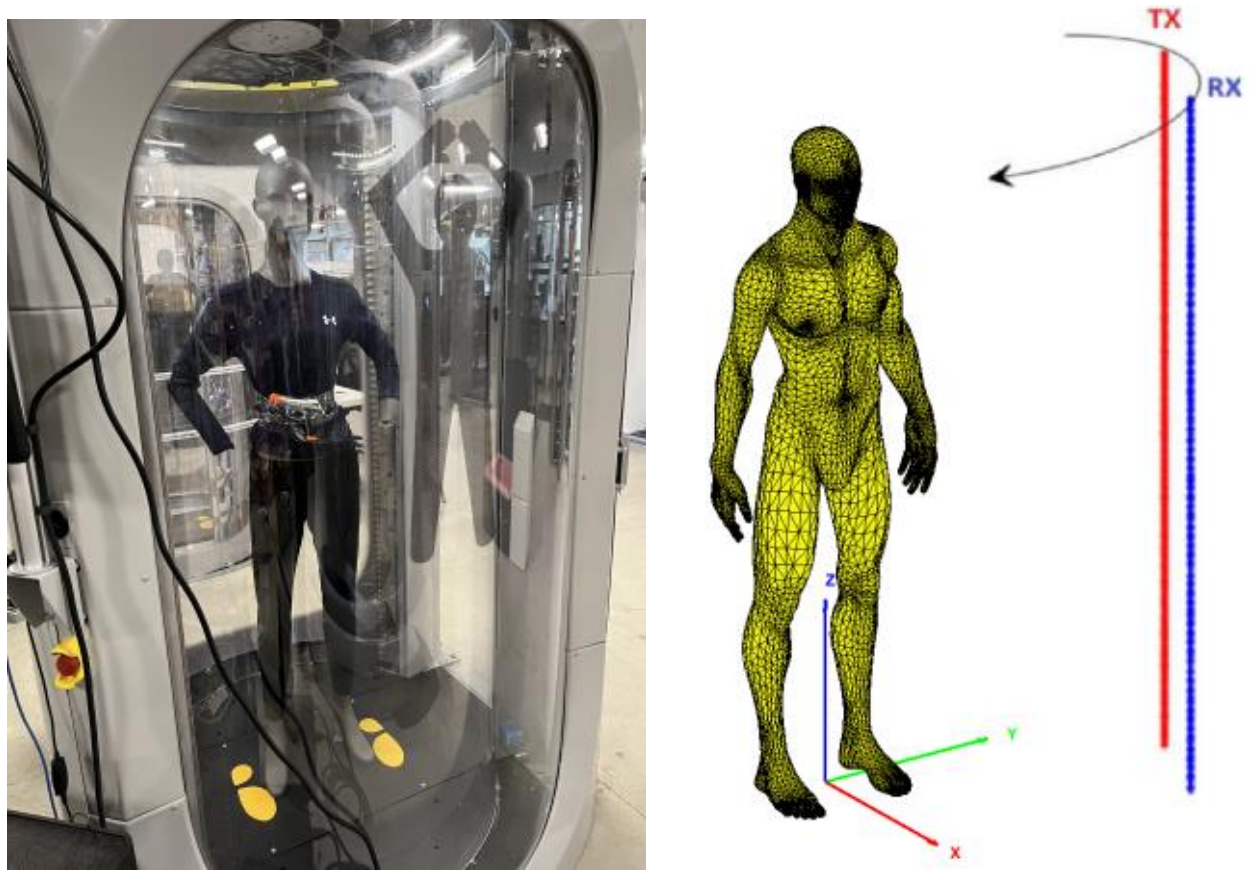

(a) (b)

Fig. 1. The cylindrical mm-wave body scanner. (a) A dummy with a plastic gun under scan. (b) The bi-static linear array rotating around the simulation model.

To overcome the aforementioned issues, we propose a shooting and scattering method (SSM) that combines the strengths of both the SBR and PDSP approaches. In SSM, each transmitter launches rays with uniform angular spacing, as in SBR. The resulting ray-body intersections are treated as scattering points, and propagation paths are then constructed following the PDSP strategy. Since each transmitter occupies a different spatial position, the resulting scattering points vary accordingly, leading to a denser and more diverse coverage of the body surface. Compared to PDSP, although the efficiency of SSM is a bit slower, this effectively mitigates the discontinuity observed in reconstructed images caused by sparse and fixed scattering points.

The second major contribution of this paper is the incorporation of dielectric materials with small permittivity value into the simulation. Conventional approaches often model both the human body and concealed metal objects as perfect electric conduct (PEC) [14]. Although [19] introduced dielectric parameters for skin and low-scattering materials, these methods only considered surface scattering. In practice, mm-waves can easily penetrate [32] into low-permittivity materials, and undergo a secondary strong reflection or scattering at the interface between the material and the underlying skin. Capturing this behavior is essential for evaluating a scanner's ability to detect such concealed items. To this end, we propose a simplified modeling method that accounts for wave penetration through low-permittivity materials in a computationally efficient manner. The accuracy of the proposed approximation is quantitatively assessed by comparison with exact refraction models. At the end of the paper, discussion of limitations and potential future improvement are provided.

## II. METHOD

To model a cylindrical body scanner for security screening, for example, displayed in Fig. 1(a), we employ a stereolithography (STL) human body phantom, in which the body surface is defined by a mesh of triangular facets. As shown in Fig. 1(b), a bi-static line array of transmitters and receivers, aligned along the z axis, rotates around the body with a fixed radius and a defined azimuth range to collect mm-wave data. At each transmitter position (specified by azimuth angle and height), rays are uniformly emitted over the angular space. The interactions between these rays and the triangular mesh are computed using the Möller–Trumbore algorithm. The interaction points serve as scattering points, similar to the PDSP method, and are used to construct potential propagation paths. Following a detailed description of the algorithm, we will discuss strategies for computation acceleration in this section.

### *A. Möller–Trumbore Algorithm*

Assuming that the 3D coordinates of a transmitter ($\mathbf{o} \in \mathbb{R}^3$) and the vertices of the triangles are known, to determine the intersection point between a given ray and a triangle in three-dimensional space, we adopt the Möller–Trumbore algorithm [33] due to its computational efficiency and robustness. Let the ray be defined as

$$\mathbf{R}(t) = \mathbf{o} + t\mathbf{d} \qquad t > 0 \tag{1}$$

where $\mathbf{o}$ is the ray origin (transmitter), $\mathbf{d}$ is the ray direction, and $t$ is the scalar distance from the origin to the intersection point. If triangle’s three vertices are

$$\mathbf{v_0},\ \mathbf{v_1}, \mathbf{v}_2 \in \mathbb{R}^3 \tag{2}$$

two triangle edges can be written as:

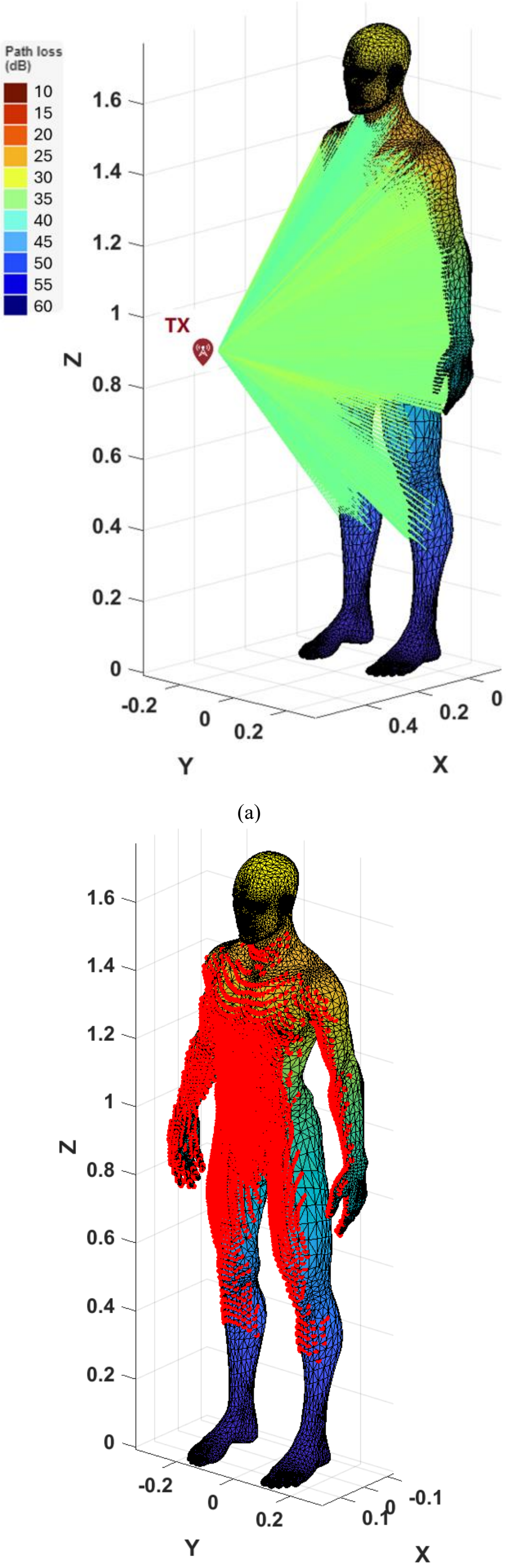

(b)

Fig. 2. Rays emit from a transmitter in (a), and the intersection points in (b) will be used as the scattering point candidates.

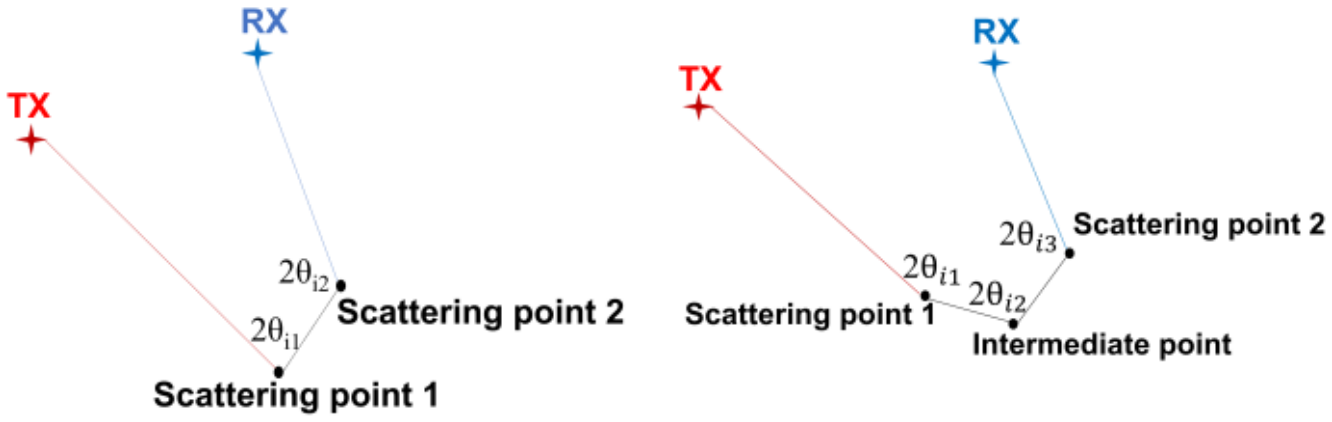

(a) (b)

Fig. 3. Multi-bounce paths created by the scattering points. (a) two-bounce path, and (b) three-bounce path.

$$\begin{cases} \mathbf{e_1} = \mathbf{v_1} - \mathbf{v_0} \\ \mathbf{e_2} = \mathbf{v_2} - \mathbf{v_0} \end{cases} \tag{3}$$

Before we calculate the intersection point, we need to first verify whether the ray is either parallel to the triangle plane or lies within it. This can be tested by computing the determinant

$$\mathbf{p} = \mathbf{d} \times \mathbf{e_2} \tag{4}$$

$$\det = \mathbf{e_1} \cdot \mathbf{p} \tag{5}$$

If $|\det| < \varepsilon$, where $\varepsilon$ is a small threshold (e.g., $10^{-8}$), the ray is parallel to (or lies in) the triangle plane. In this case, no unique intersection exists. Hence, such rays are rejected early. Otherwise, we proceed to compute the two barycentric coordinates, $u$ and $v$. The vector from $\mathbf{v_0}$ to the ray origin is

$$\mathbf{t} = \mathbf{o} - \mathbf{v_0} \tag{6}$$

The first barycentric coordinate $u$ is then computed as

$$u = \frac{\mathbf{t} \cdot \mathbf{p}}{\det} \tag{7}$$

If $u < 0$ or $u > 1$, then the intersection lies outside the triangle in the direction of edge $\mathbf{e_1}$, and this candidate triangle is discarded too. Otherwise, we proceed to compute the second barycentric coordinate $v$. Let an auxiliary vector

$$\mathbf{q} = \mathbf{t} \times \mathbf{e_1} \tag{8}$$

So, the barycentric coordinate $v$ is

$$v = \frac{\mathbf{d} \cdot \mathbf{q}}{\det} \tag{9}$$

If $v < 0$ or $u+v > 1$, then the point lies outside the triangle (in the region opposite to vertex $\mathbf{v_2}$), and no intersection is recorded. If both barycentric conditions are satisfied, the scaler parameter $t$, corresponding to the distance from the ray origin to the intersection point, is

$$t = \frac{\mathbf{e_2} \cdot \mathbf{q}}{\det} \tag{10}$$

and the intersection point in Euclidean space is

$$\mathbf{x}_{\text{int}} = \mathbf{o} + t\mathbf{d} \tag{11}$$

We will accept intersections where $t > 0$ only, i.e., the intersection lies in the forward direction of the ray.

Fig. 2 (a) shows rays emitted from a transmitter antenna locates in front of the body at coordinates $x = 0.5972m, y = -0.0575m, z = 0.9032m$, directed toward the body. We use colors to denote the range loss on the rays. Theoretically, each ray must test with all triangles using the Möller–Trumbore algorithm to find whethter an intersection exists. The scan beamwidth was set to $[-45°, 45°]$ in elevation and $[135°, 225°]$ in azimuth, with a ray spacing of $1°$. The impact of ray density on the results will be discussed in a later section. Fig. 2(b) shows the intersections points resulting from the emitted rays, which serve as candidate scattering points for path creation.

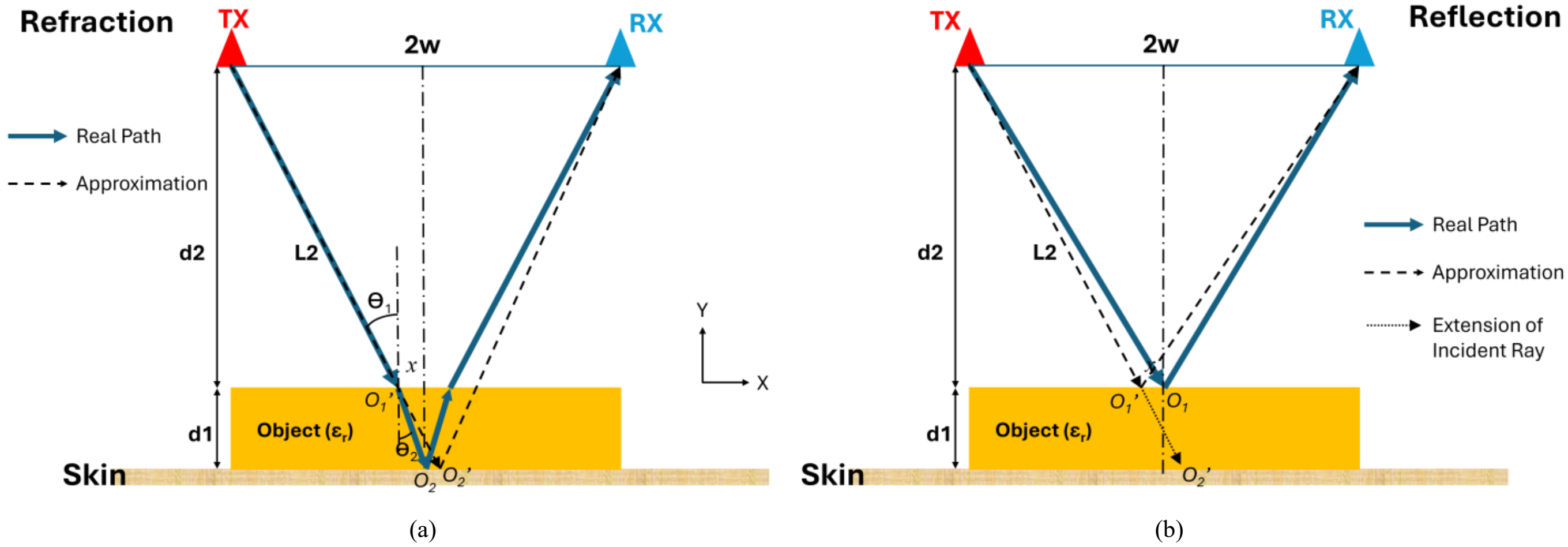

Fig. 4. Approximation of the refraction and reflection for the ray penetrating through a thin dielectric material. Ranges in the figure are not to scale.

## *B. Creating Path*

Once the ray-surface intersection points are identified, those that lie within both the receiver’s line of sight (LOS) and the beam coverage are validated as effective scattering points. For each valid scattering point, a propagation path can be created by connecting the transmitter to the point via a departure ray, and the point to the receiver via an arrival ray. The angle between the departure ray and arrival ray is denoted as $2\theta_i$, where $\theta_i$ is the angle of incidence, in accordance with the law of reflection. The scattered signal on Rx is finally computed by integrating the contribution from all paths.

Beyond single-bounce paths, multi-bounce paths can be constructed using the verified scattering points, similar in PDSP. For instance, to form a two-bounce path, each valid scattering point searches for other scattering points that are simultaneously within LOS of both itself and the receiver (also covered by the receiver’s beam). If such a pair is found, an intermediate ray is established between them, as shown in Fig. 3(a). For example, scattering point 2 is within LOS of both the receiver and scattering point 1, enabling the construction of a two-bounce path. In this case, the incident angles $\theta_{i1}$ and $\theta_{i2}$ are defined by the angles between the departure and intermediate ray, and between the intermediate and arrival rays, respectively. Similarly, for a three-bounce path, each pair of candidates scattering points checks for a third point that lies within their LOS. If such a point exists, a path consisting of a departure ray, two intermediate rays, and an arrival ray is formed, as shown in Fig. 3(b). It is important to note that incorporating multi-bounce paths significantly increases computational cost. To mitigate this, a threshold-based loss criterion is employed: any candidate path with a total estimated loss exceeding 100 dB is discarded. For example, if the combined loss of the departure and arrival rays alone already exceeds 100 dB, further search for an intermediate ray or intermediate scattering points is omitted, as any multi-bounce path containing such two rays must exceed the threshold too.

Compared to the PDSP method, where scattering points are pre-generated by uniformly meshing the body surface, the proposed SSM approach begins with casting rays uniformly from each transmitter. In PDSP, the scattering points are created first, and then departure rays are generated passively by connecting the transmitter to these points. This approach results in a non-uniform spatial distribution of departure rays, as the angular spacing between rays in both the azimuth and elevation directions is neither constant nor physically motivated. In other words, the directional sampling of radiated energy does not follow a uniform angular grid, which can lead to unnatural or biased ray distributions that deviate from the expected antenna radiation characteristics . In contrast, SSM first emits uniformly distributed rays, independent of the target geometry. Scattering points are then selected from the intersection points between these rays and the surface triangles. That is, SSM reverses the operation order of PDSP: instead of generating rays from scattering points, it generates scattering points from rays. This active and geometry-independent ray emission ensures a uniform angular coverage around the transmitter and improves the spatial consistency of the simulated data.

## *C. Acceleration*

When employs the Möller–Trumbore algorithm to compute ray–triangle intersections, since each transmitter emits a set of rays and the human body is represented by a dense triangular mesh, the total number of intersection tests increases rapidly with scene complexity. Given $N$ rays and $M$ triangles, the brute-force complexity is $\mathcal{O}(NM)$, making it computationally expensive and memory-intensive—especially considering that the full line array consists of nearly a hundred transmitters and it must rotate around to collect data at every azimuthal position. To mitigate this computational load, we can adopt two strategies: (1) reducing the number of invalid rays, and (2) reducing the number of triangles considered per ray based on causality.

We define invalid rays as those have minimal likelihood of intersecting the body surface. To reduce their generation, we adapt the elevation scanning range based on the vertical z-position of each transmitter in the line array. Let rays be emitted within the elevation range $[el_{min}, el_{max}]$ and azimuth range $[az_{min}, az_{max}]$, with uniform spacing $\Delta el$ and $\Delta az$, respectively. For transmitters near the bottom (e.g., $z \approx 0$), we set a higher $el_{min}$ (e.g., $el_{min} = 0$) to restrict ray emission to the lower hemisphere. As we move up along the line array to where the transmitter has a higher position, $el_{min}$ is gradually decreased to expand the elevation scan range, until it reaches the antenna’s beam edge. Similarly, for transmitters at the top, we restrict $el_{max}$ to reducing upward rays that are unlikely to hit the body. This adaptive strategy avoids unnecessary rays that do not contribute to valid scattering paths.

To reduce the number of intersection candidates per ray, we introduced spatial partitioning techniques based on the bounding volume hierarchy (BVH) approach [34, 35], which aims to prune large portions of the geometry that cannot possibly intersect with a given ray. We spatially partitioned the triangles according to their altitude into five large rectangular boxes, from bottom to top. Each box contains almost the same number of triangles. Note that if a triangle crosses the border of two boxes, both boxes will record this triangle. A ray will first test whether and which box it would intersect. If it intersects with one of the five boxes, all triangles within this particular box are selected to test the ray intersection. As such, triangles lying in other boxes are no need to test using the Möller–Trumbore method, thus improve the efficiency.

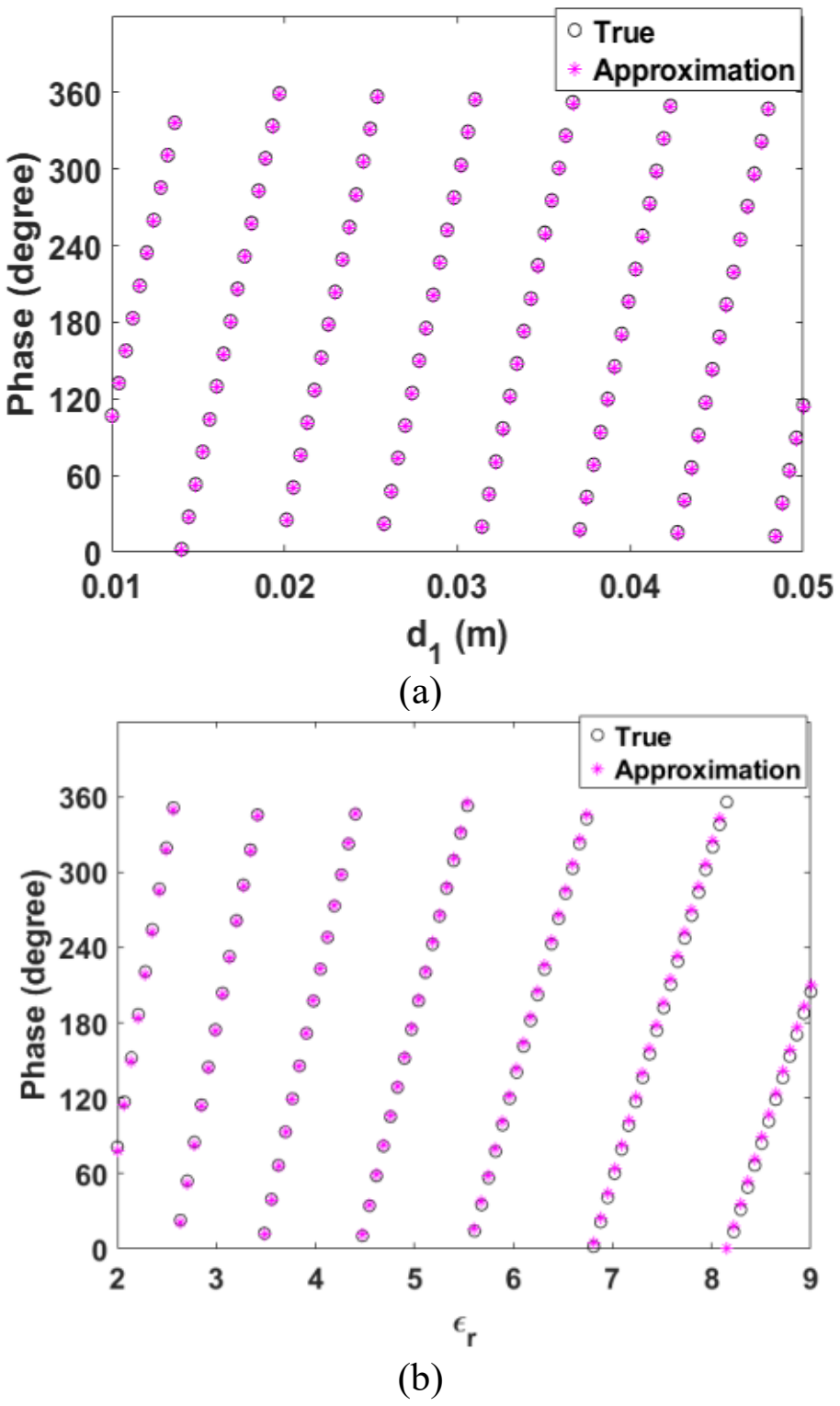

Fig. 5 Comparing the phase of the signal when F = 30GHz on Rx by true and approximated refraction path when the dielectric material thickness is varying in (a), and relative permittivity is varying in (b).

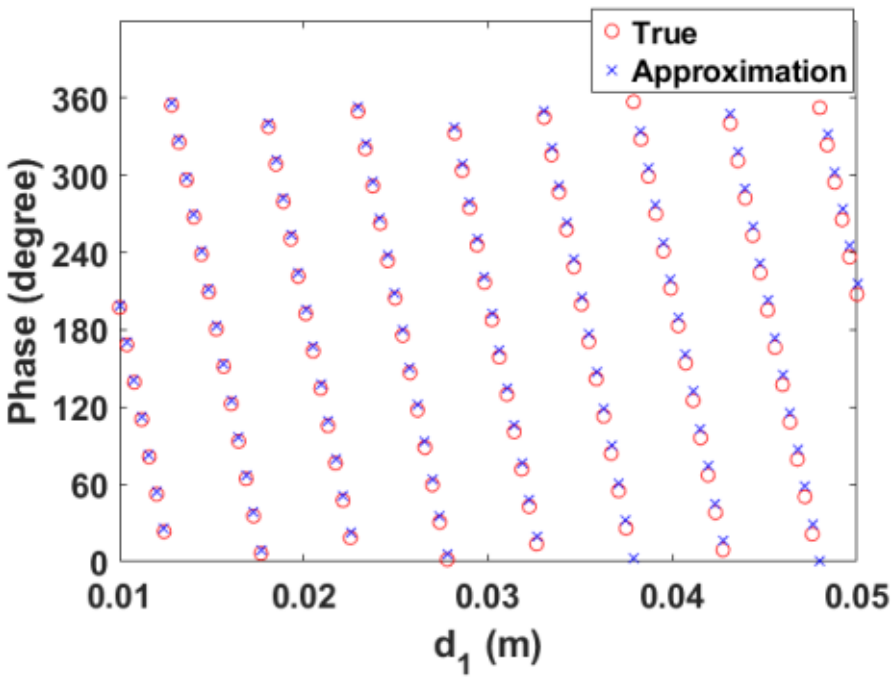

Fig. 6. Comparing the phase of the signal when F = 30 GHz on Rx by true and approximated reflection path when the dielectric material thickness is varying.

## *D. Refraction and Approximation*

In recent years, airport security has faced increasing threats from prohibited items made of dielectric materials (such as explosives). Unlike metallic objects, these materials—characterized by low permittivity and conductivity—produce weak scattering echoes under millimeter-wave (mm-wave) illumination, resulting in blurred or indistinct signatures in reconstructed images [36, 37]. This poses a significant challenge for current detection systems and necessitates a systematic evaluation of existing scanners’ capability to detect such items. Based on the outcome, future systems may need to be upgraded to effectively address this threat.

TABLE I. PHASE DELAY OF THE PATH WHEN $d_1 = 2$ cm, $\varepsilon_r = 3.5$.

| Frequency (GHz) | 16.2 | 25 | 30 | 35 | 41.7 |
| --- | --- | --- | --- | --- | --- |
| Reflection Real | 338.3° | 46.5° | 199.8° | 353.0° | 4.1° |
| Reflection Approximate | 339.9° | 48.9° | 202.7° | 356.5° | 8.2° |
| Refraction Real | 355.5° | 135.3° | 18.3° | 261.4° | 155.1° |
| Refraction Approximate | 355.2° | 134.9° | 17.9° | 260.8° | 154.4° |

Although dielectric materials are increasingly relevant to modern security threats, they have been largely overlooked in previous mm-wave scanner modelling. This is primarily because accurately modeling wave propagation through dielectric media requires handling refraction at material interfaces, which significantly complicates ray path calculations and increases computational cost. To mitigate this challenge, we propose a simplified approximation model, illustrated in Fig. 4. Consider a dielectric object with relative permittivity $\varepsilon_r$ in close contact with the human skin. Its thickness, denoted by $d_1$, is assumed to be small, as visibly bulky items are more likely to draw attention from security personnel. The distance between the object and the scanning antennas is $d_2$, and we assume $d_2 \gg d_1$. The horizontal distance between the transmitter (Tx) and receiver (Rx) is 2w, which is typically small in bistatic mm-wave scanner systems. Let $L_2$ represent the incident ray traveling in air. At the air–material interface, refraction naturally occurs, bending the ray inward due to the lower wave speed in the dielectric, resulting in a refracted angle $\theta_2$ smaller than the incident angle $\theta_1$. To simplify this process, we approximate the ray as continuing in its original direction after entering the dielectric medium, ignoring the refraction bend. It travels straight to an intersection point $O_2$’ on the skin interface. Then, a straight ray is traced from $O_2$’ to the receiver Rx as the arrival path – again no bending at the refraction. But the phase shift accumulated inside the dielectric is still accounted for by adjusting the wave speed according to the material’s permittivity $\varepsilon_r$.

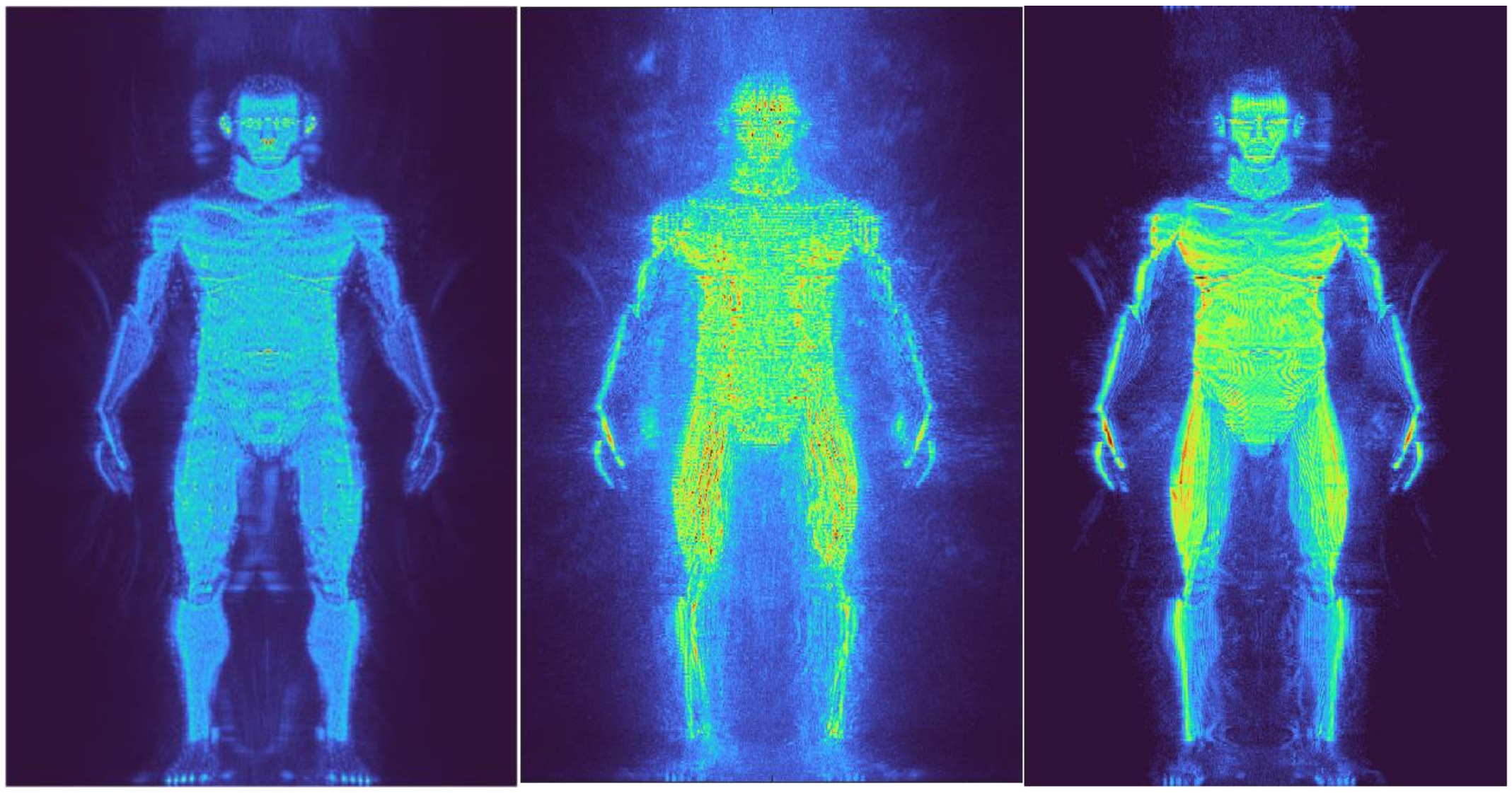

(a) (b) (c)

Fig. 7. Reconstructed raw images using the simulation data obtained by (a) PDSP, (b) SSM with $1°$ ray separation, and (c) SSM with $0.5°$ ray separation.

To further clarify the approximation, we now elaborate on how the two paths—reflection and refraction—are constructed for the wave traveling from the Tx to Rx. When a wave emitted from the Tx encounters the interface with the dielectric material, it first hits the surface at point $O_1$’. A straight line is then drawn from $O_1$’ to the Rx to approximate the reflection path, as illustrated in Fig. 4(b). For the refracted path, the wave enters the dielectric and undergoes a second scattering at point $O_2$ on the material-skin interface. However, to simplify the modeling, we approximate this path by extending the original incident ray to a virtual point $O_2$’, located on the skin surface along the same direction as the incident ray. The secondary reflection from $O_2$’ is then connected to the Rx by a straight line, ignoring the refraction at the material-air interface on the way out.

Under this approximation, for each ray emitted from the Tx that hits a dielectric surface, we record two intersection points using the Möller–Trumbore algorithm: $O_1$’ for constructing the reflection path, and $O_2$’, for constructing the refraction and second-reflection path. Importantly, two intersection points are recorded in this case only — since the indices of triangles representing dielectric materials are known in advance from the simulation model, we limit this dual-point intersection check to these triangles only. For all other triangles, i.e., those representing the body, we record only the first intersection point.

To assess the errors introduced by the proposed approximation, we present several numerical examples. Since phase accuracy plays a more critical role than amplitude [1, 13] in determining the quality of image reconstruction, our focus will be on phase comparisons. In Fig. 4, we consider a total array-to-skin distance $d_1 + d_2 = 60$ cm, a transmitter–receiver separation of $2\mathrm{w} = 11$ cm, and an operating frequency of 30 GHz. Fig. 5(a) presents the phase at the receiver for both the true refraction path and the approximated path, as the dielectric thickness $d_1$ varies from 1cm to 5cm with a fixed relative permittivity of $\varepsilon_r = 3.5$. The results demonstrate that the approximation yields phase values closely matching those from the accurate refraction model. In the second test, we fix the thickness $d_1 = 2$ cm and vary the relative permittivity $\varepsilon_r$ from 2 to 9, and the frequency is still 30 GHz. As shown in Fig. 5(b), the phase discrepancy between the accurate and approximated paths remains minimal across the range of permittivity values. Fig. 6 compares the phase responses for the reflection paths described in Fig. 4(b), with $d_1$ varying from 1 cm to 5 cm and $\varepsilon_r = 3.5$. The maximum phase error introduced by the approximation is observed to be less than $8°$, confirming the validity of the simplification under typical geometric and material conditions.

To further examine the phase error across different frequencies, Table 1 summarizes the signal phase received at the Rx for both the accurate and approximated paths, assuming $d_1 = 2$ cm and $\varepsilon_r = 3.5$. The largest phase discrepancy occurs at 41.7 GHz, where the reflection path exhibits an error of 4.1°, and the refraction path shows an error of only 0.7°. These results demonstrate that when an exhibited bistatic array is used and the dielectric object is relatively thin, the proposed approximation method significantly reduces computational complexity, and introduces negligible phase errors across a wide frequency range, validating its suitability for fast and effective modeling.

## III. Results

To evaluate the proposed SSM approach, we employed a human body phantom in STL format, as shown in Fig. 2. The body is oriented along the positive X-axis (azimuth = 0°) and comprises 34,200 triangular surface elements. A total of 256 frequencies, evenly distributed between 16.2 GHz and 41.7 GHz, were simulated. This numerical example replicates the configuration and operational workflow of the cylindrical body scanner depicted in Fig. 1(a). The scanner consists of a 2-meter-long mast equipped with a linear Tx array of 96 antenna elements [38-42] and a linear Rx array of 64 elements, both of which rotate together around the body to form a synthetic aperture in the azimuthal direction. Each Tx is paired with its four nearest Rx elements, yielding $96 \times 4 = 384$ measurement signals per azimuthal position. Assuming a full 360° rotation of the mast with an azimuthal separation of 0.5°, a complete scan produces $384 \times 720$ signals in total. The scanner configuration, including antenna placement, Tx–Rx pairing, and scanline rotation, follows that in [16, 17]. However, we must emphasize that the SSM computational methodology is general and not limited to this particular scanner design; it is applicable to a wide range of system configurations.

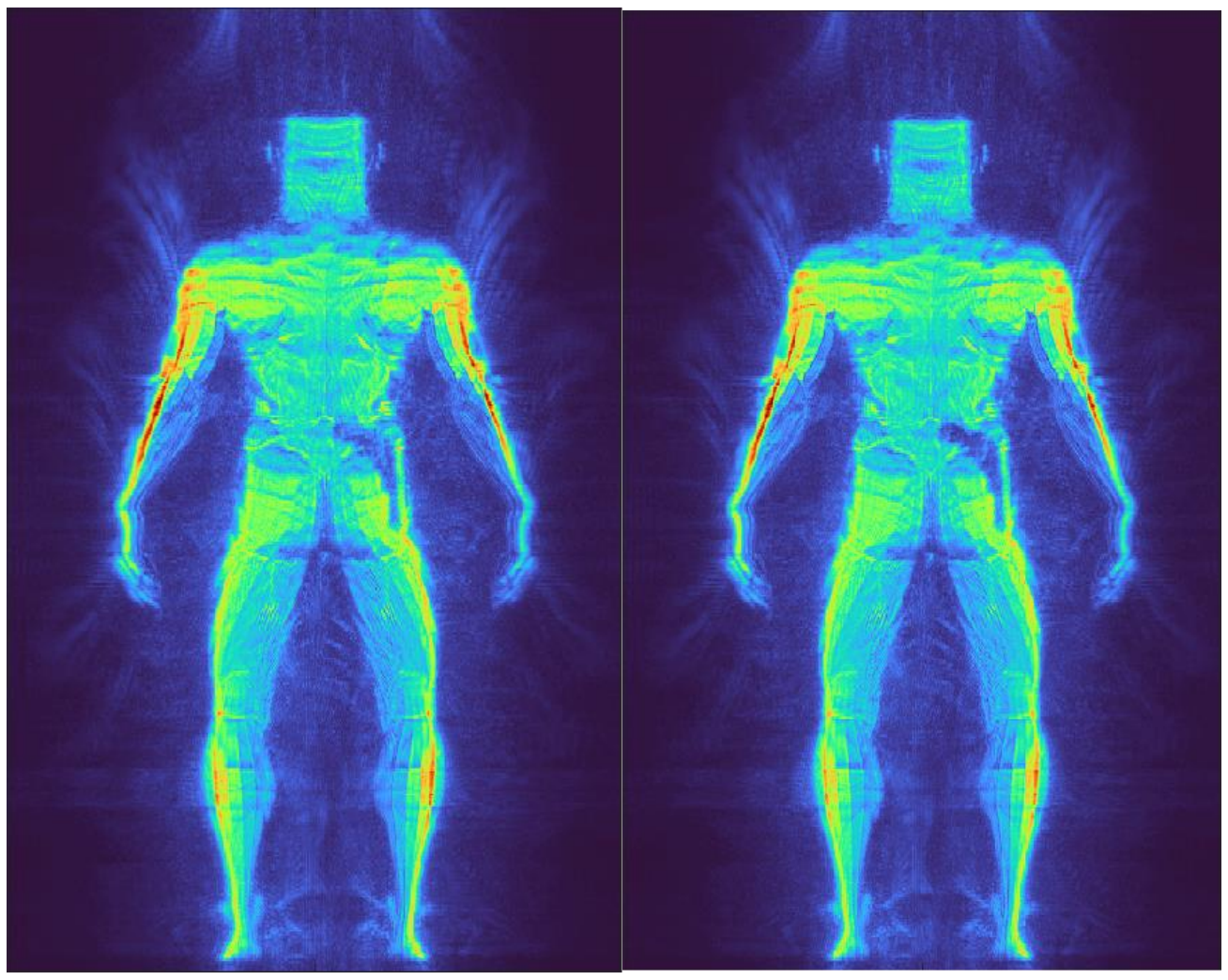

Fig. 8. Back view of the body reconstruction with a plastic gun hooked on the waist. (a) considers the wave penetration through the gun and the scattering from the gun-skin interface, and (b) ignores wave penetration and secondary reflection.

TABLE 2. Ray density and accuracy Investigation .

| **Ray separation** | **1°** | **0.5°** | **0.25°** | **0.125°** | **0.4°** |
| --- | --- | --- | --- | --- | --- |
| Total ray launched | 8281 | 32,761 | 130,321 | 519,841 | 51,076 |
| Valid rays | 3140 | 12,566 | 50,178 | 201,240 | 19,693 |
| Compared to $\lambda_{min}$ | $1.2\lambda_{min}$ | $0.61\lambda_{min}$ | $0.3\lambda_{min}$ | $0.15\lambda_{min}$ | $0.5\lambda_{min}$ |
| Signal phase on Rx1 | −119.8° | −104.1° | −158.3° | −154.5° | −172.4° |
| Signal phase on Rx2 | 62.3° | 65.0° | 51.4° | 54.2° | 49.6° |
| Signal phase on Rx3 | −129.1° | 114.2° | 138.4° | 134.6° | 125.6° |
| Signal phase on Rx4 | 160.0° | −143.0° | −106.8° | −106.4° | −120.4° |

As the mast rotates around the body, each antenna element must rotate about its own axis to maintain its beam pointing toward the Z-axis. This necessitates dynamic adjustment of the azimuthal range of the emitted rays based on each antenna’s azimuthal position. For simulation, both Tx and Rx elements were assigned a beamwidth of 90° in azimuth and elevation. Simulations were executed using an Nvidia RTX 4090 GPU. The computation time per azimuthal position ranged from 30 seconds to 1.5 minutes, depending on the number of valid rays and propagation paths generated. A complete 720-position scan, with ray separations of 0.5° in both azimuth and elevation and a maximum of two bounces, required approximately 10.5 hours. When the angular separation was increased to 1°, the total computation time was reduced to approximately 3 hours.

The simulation data obtained via the proposed SSM framework were imported into the body-scanner platform (Fig. 1) in our lab for image reconstruction. Although advanced reconstruction algorithms have been developed [43-66], our scanner adopts the fast Fourier transform (FFT) algorithm due to its high efficiency. The 3D image reconstruction for each scan took approximately 1.5 seconds, followed by a maximum-intensity projection along the desired viewing direction. Fig. 7 presents the normalized front-view images reconstructed from simulation data, without any post-processing. Fig. 7(b) corresponds to the case where the ray separation was set to 1° in both azimuth and elevation directions, while Fig. 7(c) shows the result for a finer separation of 0.5°. As expected, denser ray coverage provides more signal diversity and improves the signal-to-noise ratio (SNR), resulting in sharper and more continuous images. For comparison, Fig. 7(a) displays an image reconstructed using simulation data generated by the PDSP method. Despite the ray–scattering point connections being defined at a quarter-wavelength spacing at the highest frequency, the resulting image appears as a set of sparsely connected bright spots rather than a continuous surface. This is because, in PDSP, the scattering points are fixed and do not adapt to ray coverage — spacing between these fixed points do not have any chance illuminated by any ray. Such limitations are mitigated in SSM. As rays are emitted uniformly in space and scattering points are formed dynamically through ray-triangle intersections, different transmitters can illuminate different parts of the same triangle. This leads to effectively denser scattering coverage, thereby producing a pixel-continuous image. Another notable observation is the brightness imbalance in Fig. 7(a). The pixel intensities over most parts of the body are significantly dimmer compared to those in Figs. 7(b) and (c). This is primarily due to the high-intensity reflections from the nostril region in the STL model, where the face is composed of numerous small triangles. In PDSP, at least one scattering point is assigned per triangle, as such, high-density rays between the face and the antenna array create disproportionately strong reflections. These strong responses suppress the intensity elsewhere on the body. In contrast, the SSM approach emits spatially uniform rays, ensuring that all parts of the body surface have equal opportunity to be illuminated. This results in more uniform pixel values across the image.

In the simulation, a plastic gun was tightly affixed to the subject’s back. The gun material was modeled as polyamide 66, a low-scattering dielectric commonly used in plastics. Its complex permittivity ranges from $2.78 - 0.0077i$ to $4.3 - 0.0053i$ within the frequency band of interest. Fig. 8 presents the reconstructed back-view images under two modeling assumptions. In Fig. 8(a), wave penetration into the dielectric material and a second bounce at the gun-skin interface were both considered. In contrast, Fig. 8(b) models only the surface reflection at the air–gun interface, ignoring internal propagation and secondary scattering. Both reconstructions used a ray separation of 0.5° in azimuth and elevation. In each case, the gun is visible, though less prominently than typical metallic objects. The outline of the gun in Fig. 8(a) appears more blurred than in Fig. 8(b), due to interference introduced by the wave reflections at the gun–skin interface [67]. This highlights the increased difficulty of detecting non-metallic threats made of materials with low permittivity in practice.

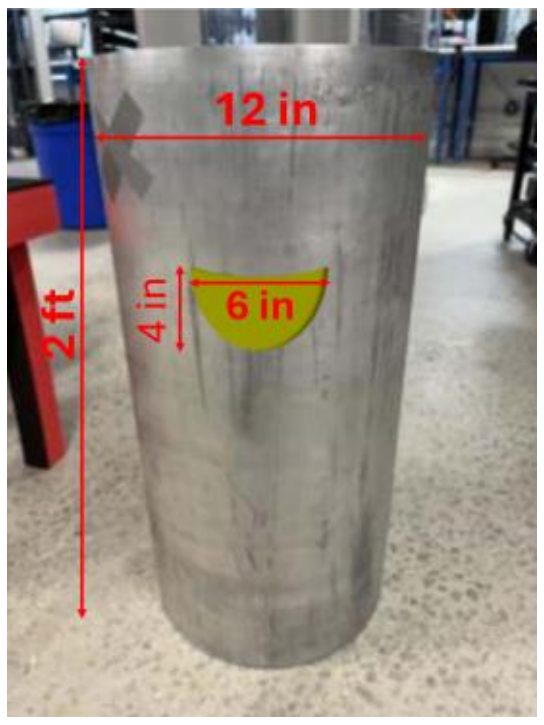

Fig. 9. The cylinder object used for testing the discrepancy between measurement and simulation.

TABLE 3
PHASE COMPARISONS OF EXPERIMENTS VS SSA

| Frequency | Rx # | Experiments | SSM simulation | Discrepancy |
| --- | --- | --- | --- | --- |
| 16.2 GHz | 1 | $137.1°$ | $141.2°$ | $4.1°$ |
| | 2 | $-77.8°$ | $-85.1°$ | $7.3°$ |
| | 3 | $-135.2°$ | $-141.7°$ | $6.5°$ |
| | 4 | $-123.9°$ | $-120.5°$ | $3.4°$ |
| 30 GHz | 1 | $-79.9°$ | $-71.3°$ | $8.6°$ |
| | 2 | $-94.5°$ | $-88.7°$ | $5.8°$ |
| | 3 | $-98.5°$ | $-109.4°$ | $10.9°$ |
| | 4 | $-107.4°$ | $-117.6°$ | $10.2°$ |
| 41.7 GHz | 1 | $-25.6°$ | $-12.9°$ | $12.7°$ |
| | 2 | $-79.1°$ | $-98.8°$ | $19.7°$ |
| | 3 | $123.4°$ | $136.4°$ | $13.0°$ |
| | 4 | $162.9°$ | $188.1°$ | $15.3°$ |

## IV. COMPARISONS AND DISCUSSION

In this section, we will explore the impact of ray separation on the simulation accuracy, and then discrepancy between SSM-based simulations and experimental. Finally, current limitations and future improvement of SSM will be discussed.

Increasing ray density generally improves the accuracy of SSM simulations, but at the cost of significantly longer computation time. As demonstrated in Fig. 7, ray density can noticeably affect the final image quality. Therefore, it is crucial to determine the minimum ray resolution that yields acceptable accuracy within a tolerable computational budget. To quantitatively evaluate this, we positioned the Tx in front of the body model as shown in Fig. 2. Four Rxs were placed at fixed coordinates with their $x = 0.5972m, y = 0.0575m$, and vertical positions at $z_1 = 0.8707m$, $z_2 = 0.8985m$, $z_3 = 0.9263m$, $z_4 = 0.9541m$, respectively. Simulations were first conducted using ray separations of $1°$, $0.75°$, $0.5°$, and $0.25°$ in both elevation and azimuth, with the beamwidth maintained at $[el_{min}, el_{max}] = [-45°, 45°]$ and $[az_{min}, az_{max}] = [135°, 225°]$. For example, with $1°$ separation, $91 \times 91 = 8,281$ departure rays were emitted from the Tx, but only 3,140 rays successfully intersected the body (valid rays). The maximum spacing intersection points on the body surface was approximately 8.7 mm, or about $1.2\lambda_{min}$, where $\lambda_{min}$ is the wavelength of the highest operating frequency. When the angular resolution is halved in both directions, the total and valid ray counts roughly quadruple, as summarized in Table 2. As ray density increases, the phase measurements at all Rxs converge at the expense of computational load. Table 2 shows that the results (phase measured at 30 GHz) from 0.25° and 0.125° separations are closely aligned, whereas 1° and 0.5° show noticeable deviations. To balance efficiency and accuracy, we recommend that the spacing between intersection points on the body surface be smaller than $0.5\lambda_{min}$. Based on the current antenna-to-body geometry, this requires an angular ray separation of no larger than $0.4°$. As shown in the rightmost column of Table 2, the $0.4°$ configuration yields phase deviations under $20°$ compared to the results from $0.25°$ and $0.125°$, across all four Rxs.

Illustrated in Fig. 9, an aluminum cylinder was selected for experimental validation. The cylinder is 2 ft in height, with an outer diameter of one foot and a wall thickness of one inch. We chose this object because it is a standard test object designated by the IEEE for mm-wave security scan development [68], and its simple geometry facilitates the creation of an identical simulation model. To emulate the presence of a dielectric item, a plastic object made of polyamide 66 (thickness: 1 inch) was tightly affixed to the cylinder’s outer surface. The cylinder was supported on hard-paper boxes during scanning, raising the cylinder's bottom 2 ft above the floor to reduce floor-reflection interference during the measurement. An equivalent simulation was carried out to replicate the experimental setup, using a ray separation of $0.25°$ in both azimuth and elevation directions. The simulation adopted identical geometry and material parameters to ensure fair comparison. We then compared the measured and simulated signal phases at multiple receiving positions. The results of this comparison are summarized in Table 3. In the table, we compare the received signal phase at three representative frequencies — 16.2, 30, and 41.7 GHz — using the same transmitter and the four receiver locations previously described in the ray-separation accuracy test. The largest phase discrepancy between the simulation and experiment was observed at 41.7 GHz on Rx #2, with a deviation of 19.7°, which can be assumed an acceptable range for most applications.

Fig. 10 offers a more straightforward comparison of the advantages and disadvantages of HFSS SBR+, PDSP, and SSM using a radar chart, evaluated across five aspects: complexity, efficiency, required computer memory, scalability, and accuracy. Each aspect is rated qualitatively at three levels: high, medium, and low. For example, HFSS SBR+ requires explicit modelling of rough surfaces and the numerical solution of Fresnel equations on curved (often spherical) surfaces. As a result, both its complexity and memory demand are high, while its computational efficiency is relatively low. PDSP is the most efficient among the three, but its accuracy is limited due to the use of fixed scattering points for all transmitters. SSM basically combines the strengths of both HFSS SBR+ and PDSP. It simulates scattering rather than reflection on curved surfaces, and generates adapted scattering points according to transmitters, resulting in good accuracy, but like HFSS SBR+, its high accuracy relies on the use of dense ray sampling. In addition, the term “scalability” in this context refers to the approach’s ability to handle triangle pieces of vastly different sizes, a scenario that significantly changes PDSP, but both SSM and HFSS SBR+ are inherently more robust in this regard and thus immune to such limitations.

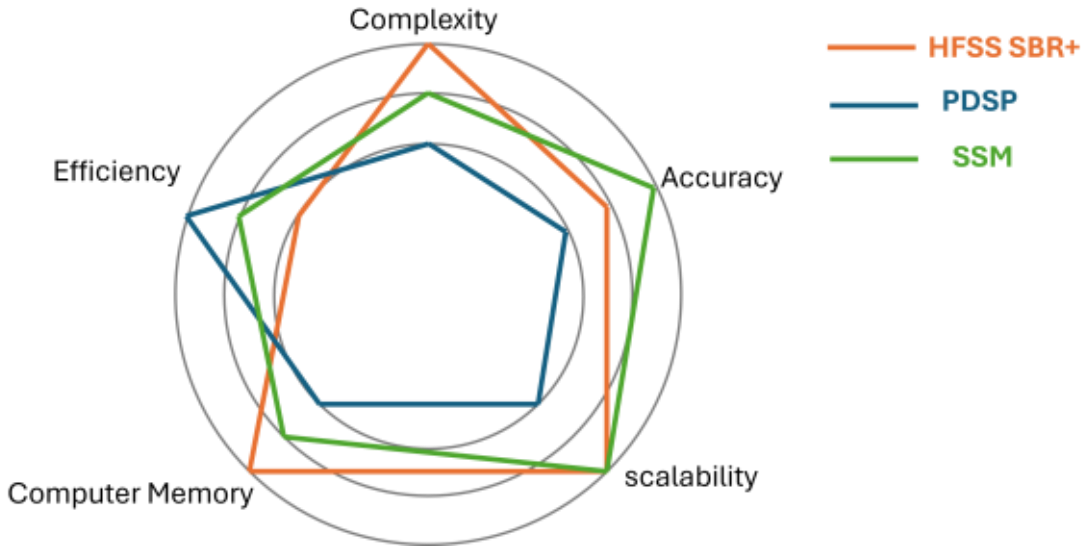

Fig. 10. Radar chart for comparing HFSS SBR+, PDSP, and SSM.

The current SSM framework offers a more physically consistent approach to modeling ray illumination and body scattering. It also enables the modeling of scattering from low-permittivity dielectric materials in direct contact with the human body. However, the simplified dielectric model used in this paper—represented as a solid block—may be limited in its ability to capture the scattering behavior of objects with complex internal structures. For instance, a real firearm may contain hollow regions or air gaps, forming a multilayer structure that induces multiple internal reflections. The challenge is further exacerbated by the inherently weak scattering signature of such items, making them possibly more difficult to detect in reconstructed images. All Radar-based models—including ray tracing, SBR methods, PDSP, and SSM—are generally insufficient for accurately simulating such multilayer dielectric structures. In contrast, full-wave electromagnetic solvers have a clear advantage for these complex scenarios. A promising direction for future research may involve integrating near-field full-wave techniques to simulate complicated local regions with high fidelity, alongside radar-based approaches for global modeling. Meanwhile, artificial intelligence techniques also merit exploration [69-76], as they hold the potential to more effectively fuse near-field and far-field data in a computationally efficient manner.

Finally, in Section 2, we introduced a spatial partitioning technique based on the BVH approach. The space was simply divided into five sub-spaces. Once a ray intersects one of these subspaces, this ray will still need to be tested with all triangles within this sub-space. In more advanced BVH frameworks, a set of geometric primitives – such as triangles – is organized into a binary tree, where each node in the hierarchy encloses a subset of the primitives using a bounding volume, typically the axis-aligned bounding box (AABB). The test starts with a single root AABB, then the box recursively partitioned into two child nodes, each containing a subset of the primitives, and each associated with its own AABB. The recursive subdivision continues until a terminal leaf – the exact triangle – is found. Hence, if the AABB approach can be included, the search of the intersection triangle will be further efficient.

## V. Conclusion

Modern microwave imaging systems are moving toward more integrated and efficient machines [77-81], able to provide higher-accurate images. The proposed SSM method provides a physically consistent and computationally efficient solution for simulating mm-wave body scanning, involving the scenario of low-permittivity dielectric threats [82]. By adaptively generating scattering points and incorporating simplified modeling of wave-material interactions, SSM achieves a good balance between accuracy and speed. Comparative studies with PDSP and HFSS SBR+ demonstrate its superior performance in terms of efficiency, scalability, and realistic representation of body scattering. Although challenges remain in modeling multi-layer dielectric items, SSM establishes a promising foundation, which can be further enhanced through hybrid full-wave techniques.